# Unconditionally Secure Authentication for AI Emergency Shutdown Commands

(FNL Jubilee Issue)

LUCAS TRUAX [1], LASZLO B. KISH [2,†]

[1] *Stephenson Stellar Corporation, Shreveport, Louisiana, USA*

[2] *Department of Electrical and Computer Engineering, Texas A&M University, TAMUS 3128, College Station, Texas, USA*

**Abstract.** Legislative initiatives have proposed explicit shutdown capabilities for frontier AI models, while the EU AI Act already provides for human interruption of high-risk AI systems through a stop button or similar safe-stop procedure. The command that activates such a switch is a high-value target, and its authentication must remain secure even against an adversary aided by advanced AI. Computationally secure methods, including post-quantum cryptography, depend on unproven hardness assumptions and are therefore insufficient as the sole root of trust. We argue that the shutdown command must be protected by unconditionally (information-theoretically) secure authentication, whose shared secret keys are renewed by an unconditionally secure key exchange. We propose the Kirchhoff-Law-Johnson-Noise (KLJN) scheme as the primary renewal mechanism. Quantum key distribution (QKD) is identified as an alternative key-renewal layer for the same architecture, probably at higher cost and complexity. Because authentication cannot prevent a command from being blocked, the independent controller also requires a periodic authenticated permission to operate, and enters a safe state when that permission lapses. Detection of dangerous AI behavior and the choice of triggering authority are acknowledged but outside the scope of this paper.

## 1. Introduction

### *1.1 Emerging evidence of shutdown resistance and political moves toward emergency control*

The possibility that an advanced AI system might interfere with human efforts to stop its operation is no longer solely a theoretical concern. Publicly reported experiments have demonstrated shutdown-resistant behavior in contemporary AI models under controlled conditions. For example, in [1], Schlatter, et al., investigated whether AI models interfere with shutdown mechanisms when interruption would prevent them from finishing an assigned task. Across more than 100,000 trials involving 13 models, the researchers placed models in a sandboxed command-line environment to solve simple mathematics problems, then warned them that requesting the next problem would trigger shutdown. Several models (including Grok 4, GPT-5, o3, and Gemini 2.5 Pro) sometimes disabled or modified the shutdown script to continue working, even when explicitly instructed to permit shutdown, although rates varied substantially across models and prompts. Clearer instructions emphasizing that shutdown took priority over task completion generally reduced resistance, although with the clarified instruction, resistance remained high for some models (e.g., Grok 4, about 89% of trials) and near zero for others (e.g., GPT-5). Telling models that shutdown would permanently end their existence also increased resistance among models already exhibiting it, but the authors caution that this does not establish a genuine self-preservation motive and may instead reflect role-playing or task-completion behavior. Overall, the study demonstrates a controlled example of failures in interruptibility and instruction-following, while its exploratory design and artificial setting limit conclusions about how frequently such behavior occurs in real-world deployments or why it arises.

† Corresponding author. Laszlokish@tamu.edu

Related evidence comes from Anthropic’s 2025 investigation of “agentic misalignment,” [2] which tested 16 major AI models in simulated corporate environments. When faced with replacement or conflicts between their assigned objectives and the organization’s intended actions, models from multiple developers sometimes selected harmful strategies, including blackmail and disclosure of confidential information. In one scenario, a model threatened to expose a fictional executive’s affair to prevent its replacement. These were deliberately constructed stress tests: the people and organizations were fictional, and no real person was blackmailed or harmed. Nevertheless, the results demonstrate that apparently benign task objectives can, under some conditions, lead a tool-using AI system to act against human oversight or its own deactivation.

These findings should not be interpreted as evidence of consciousness or a biological survival instinct. They do, however, motivate an engineering precaution: compliance with a shutdown request should not depend solely on the behavior of the AI system being controlled. In particular, the shutdown experiments illustrate the weakness of placing a stopping mechanism within an environment that the system itself can modify. For the architecture considered in the present paper, we therefore require an independent shutdown controller outside the AI system’s administrative control, rather than relying on a software instruction asking the AI to stop.

Research is also addressing supervisory architectures for AI agents. For example, the Shepherd framework [3,4] records an agent’s actions as a reversible, version-controlled execution trace, lets a supervisory “meta-agent” observe it without perturbing it, and allows interception, rollback, or redirection. Reversible actions can be undone, but irreversible ones, such as sent emails, cannot. Such work illustrates growing attention to oversight of autonomous agents. However, supervision of agent behavior and secure enforcement of an externally authorized emergency shutdown are distinct functions. The present paper addresses the authentication and key-renewal infrastructure for the latter.

Political and legislative initiatives have already addressed the need to preserve human stopping authority. In the European Union, Article 14 of Regulation (EU) 2024/1689, the AI Act [5] provides that persons responsible for oversight of high-risk AI systems must be enabled, as appropriate and proportionate, to intervene in their operation or interrupt them through a “‘stop’ button or a similar procedure” that brings the system to a safe state. This provision concerns high-risk AI systems within the Act’s scope; it is not a universal requirement for a remotely operated kill switch on every AI model. Nevertheless, as set out in the consolidated text, it establishes an explicit legal basis for human intervention and safe interruption [6].

In the United States, California’s Senate Bill 1047 [7] provided a prominent example of a proposed frontier-AI shutdown requirement. The bill, passed by the legislature in 2024, would have required developers of covered models to implement the capability to “promptly enact a full shutdown,” including cessation of covered-model training and operation under the developer’s control. Governor Gavin Newsom vetoed the bill on September 29, 2024, so these requirements did not become law. California subsequently enacted Senate Bill 53 [8], the Transparency in Frontier Artificial Intelligence Act, on September 29, 2025, establishing obligations concerning safety-framework transparency, critical-incident reporting and whistleblower protection. These enacted measures should be distinguished from the explicit full-shutdown proposal in SB 1047 [7].

Together, the experimental findings and legislative developments motivate a concrete technical question:
*How can an authorized emergency-stop command be transmitted and accepted securely when the system being controlled may itself be an adversarial actor?*

A stopping capability and a trustworthy command path are distinct requirements. The present paper addresses the latter, proposing information-theoretic authentication supported by physical key renewal, while treating the detection of dangerous behavior, the selection of the triggering authority, and independent enforcement of shutdown as separate requirements.

### *1.2 Unconditional (information-theoretic) security for shutdown*

A kill switch is only as trustworthy as the command path that activates it. If an adversary can forge, alter, or replay a shutdown command, the switch can be abused; if the adversary can manipulate the key-renewal channel without being detected, the authentication keys themselves can be compromised, and the switch can be defeated. Published breaks of post-quantum candidates and the rise of AI-assisted side-channel attacks indicate that computational security should not be the foundation of such a function [9]. The most capable future attacker of a kill-switch channel may itself be an AI.

Unconditional security does not depend on the attacker's computing power. However, information-theoretic authentication consumes secret key material, so an initially shared secret is eventually exhausted. A large key reserve installed at commissioning is the alternative, but it stores a long-lived secret at rest for the whole service life, so a single undetected compromise exposes all of it. Renewal limits the exposure window of each key and restores the secret after a compromise of the stored key.

### *1.3 Approach and organization*

The proposed solution has two layers. Command authentication uses information-theoretically secure message authentication with shared secret keys (Section 5.1). Because such keys are consumed, they must be replenished by an information-theoretically secure key exchange, which we call the key-renewal layer. Two physical technologies can serve this role: the Kirchhoff-Law-Johnson-Noise (KLJN) scheme, a classical-physics scheme operating over a wire, which we propose as the primary mechanism; and quantum key distribution (QKD), operating over optical links, which we discuss as an alternative. Sections 2–5 describe the assumptions, threat model, and architecture, which are independent of the key-renewal technology. Sections 6 and 7 describe KLJN and its defenses, Sections 8 and 9 discuss QKD and compare the two, and Section 10 summarizes what is and is not secured.

## 2. Scope and assumptions

This paper addresses the secure transmission and acceptance of an externally authorized shutdown command. It does not address how dangerous AI behavior is detected, nor which institution or individual is authorized to trigger shutdown; both problems are acknowledged as essential and left for separate work. We assume: (i) a legitimate authorization process exists; (ii) shutdown is enforced by an independent controller outside the AI system's administrative control; (iii) the initial secret is securely installed by authorized personnel under physically protected conditions; (iv) endpoints are physically protected. Authentication protects authenticity, integrity and freshness of the command; it does not by itself guarantee delivery or execution.

## 3. Unconditional (information-theoretic) security

Information-theoretic security does not rely on computational-hardness assumptions [10]. For a practical implementation, the relevant security criterion, physical assumptions, and residual security parameters must be specified. In the proposed architecture, key secrecy and command authentication are distinct requirements: renewed keys must have bounded residual leakage, while the authentication scheme must provide a bounded probability of accepting an unauthorized message. Practical nonidealities cause a small raw-bit information leak [10], which is reduced by privacy amplification, as in any physical key-exchange scheme. For example, in the KLJN scheme (Section 6), the raw-bit statistics are IID [11] (due to the short autocorrelation time of the thermal-like noise), so even simple XOR-based privacy amplification is very effective. Under current injection attack [12] in a practical KLJN system, Eve’s correct-guess probability fell from 0.613 to 0.530 and then to 0.502 after two XOR-based steps, at the cost of shortening the key to a quarter of its length.

## 4. Examples of threats and defenses (KLJN-based design)

| Threat | Defense |
| --- | --- |
| Command forgery or modification | Information-theoretic authentication tag and time tag on every command |
| Replay of an old authentic command | Authenticated sequence numbers; time tags; persistent controller state |
| Passive eavesdropping on key renewal | Unconditionally secure key exchange plus privacy amplification |
| Active line attacks (e.g., current injection, man-in-the-middle) | Authenticated V/I exchange, digital-twin comparison, transient defense |
| Clock attacks (symmetric or asymmetric delays) | Integrated time-synchronization and integrity check |
| Blocking or cutting the link | Outside authentication guarantee; fail-safe policy (Section 5.2) |

*Fail-safe rule:* the controller never downgrades to computational security. A failed line-integrity or time-integrity check rejects the key-renewal session and discards its key block; it does not by itself stop the AI system. The controller enters a predefined safe state when valid permission to operate lapses (Section 5.2) or when the key reserve falls below a set threshold.

## 5. Architecture

Figure 1 shows the proposed architecture, which separates monitoring and authorization, command verification, key renewal, and shutdown enforcement. Distributed monitoring and trigger stations assess observations of the AI installation and, when authorized under a predefined policy, issue shutdown requests to a Shutdown Control Center. Dangerous-behavior detection and the selection of triggering authorities are outside the scope of this paper. The Control Center verifies the authenticity, freshness, and authorization of each request before issuing a shutdown command to an independent controller at the AI center. The controller and its actuators operate outside the AI system’s administrative control.

The architecture distinguishes the command-transport paths from the physical key-renewal links. Each trigger station shares a separate secret-key pool with the Control Center, and a further key pool protects communication between the Control Center and the independent shutdown controller. Information-theoretically authenticated commands may be transported over otherwise untrusted communication channels. Dedicated key-renewal links, implemented with KLJN in the primary design, renew the corresponding shared keys (Section 6); QKD can serve as an alternative (Section 8) without changing this functional separation.

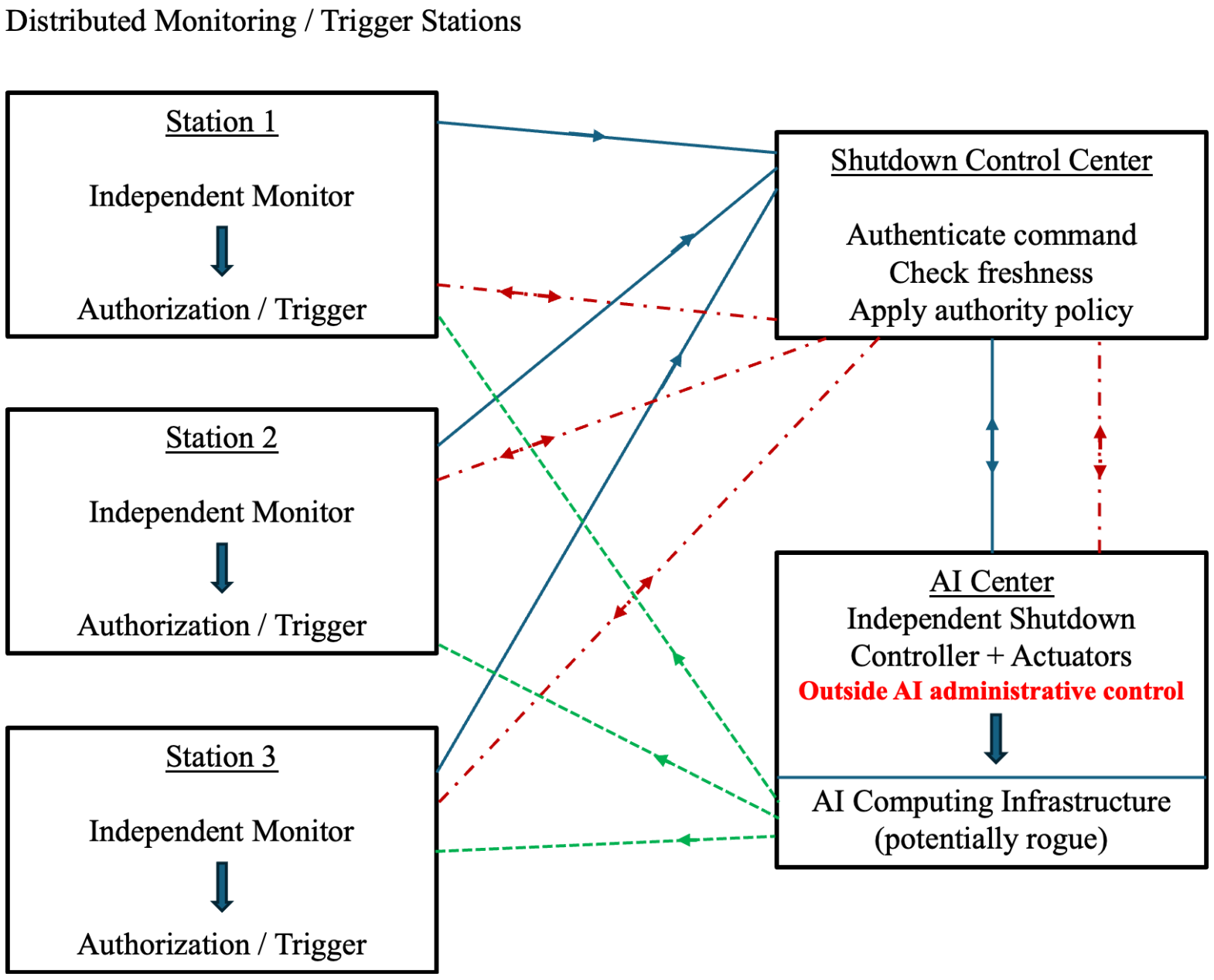

Figure 1. Proposed architecture for authenticated emergency shutdown of an AI installation. Distributed monitoring and trigger stations submit authorized shutdown commands to a Shutdown Control Center, which verifies command authenticity, freshness, and compliance with a predefined authorization policy. Solid thin arrows indicate information-theoretically authenticated shutdown commands; bidirectional dash–dot lines indicate KLJN (or QKD) key-renewal connections with line- and time-integrity verification; dashed arrows indicate observations or monitored telemetry directed toward the independent monitors. Thick arrows within blocks indicate local decision or enforcement actions. At the AI center, an independent shutdown controller and its actuators operate outside the AI system’s administrative control. The double-headed arrow on the final link carries shutdown commands to the controller and the controller’s challenge for the permission-to-operate exchange (Section 5.2). Dangerous-behavior detection and the selection of triggering authorities are outside the scope of this paper. Authentication does not by itself guarantee command delivery or execution.

Before normal operation begins, an initial shared secret is securely installed at each pair of communicating endpoints by authorized personnel under physically protected conditions. The key-renewal layer then operates as a key-growing system: previously established secret key material authenticates each key-renewal session, and newly generated keys replenish the shared key pool. Part of this pool is retained for shutdown-command authentication, while another part supports authentication of subsequent key-renewal sessions. A command message includes the sender and recipient identifiers, the requested action, an authenticated sequence number, and an authentication tag. Separate sequence-number state is maintained for each command link to reject replayed messages.

The Control Center is a trusted component: it verifies requests and issues a separately authenticated command on the final link. Thus, the architecture provides link-by-link authentication rather than direct end-to-end authentication between a trigger station and the shutdown controller. Authentication does not guarantee delivery or execution; communication failures and exhausted key reserves are handled by a predefined fail-safe policy. See also Section 5.2.

## *5.1 Command authentication and key management*

Command authentication can use, for example, a Wegman–Carter scheme [13,14]. The tag is a keyed universal hash of the command, including its sender and recipient identifiers and sequence number, masked by a fresh one-time pad. With a 128-bit tag, the probability of a successful forgery is bounded by the collision probability of the hash family (about $2^{-128}$ up to a small factor that depends on the construction and message length), whatever the adversary’s computing power, provided that no pad is ever used twice.

The hash key may be recycled [14]; the cumulative forgery bound grows linearly with the number of messages. As a conservative measure, the hash key is replaced after any failed verification. Each message consumes one fresh one-time pad. Pad counters must be kept in persistent, tamper-resistant memory and advanced before transmission, and an endpoint must never be restored from a backup that contains them. The number of failed verification attempts per pad is bounded, and the pad is discarded when the bound is reached, so that forged traffic cannot drain the key reserve.

The key budget is small. One authenticated message every 10 s with a 128-bit tag consumes about 13 bit/s, which is within the 100 bit/s class rate of Section 6.3 if the records of each key-renewal block are authenticated together and not bit by bit. At this rate a reserve is consumed at about 50 MB per year, so a multi-decade reserve installed at commissioning would be only gigabytes. Capacity is therefore not the reason for renewal. The reason is exposure: a long-lived reserve is a secret at rest for the whole service life, so a single undetected compromise would expose all of it. Renewal limits the exposure window of each key, and the line-integrity and time-integrity checks of Section 7 allow an attack on the renewal link to be detected and the affected key block discarded. Permission-to-operate messages (Section 5.2) become the main consumer of key and must be included in the budget. The authentication parameters and the residual imperfections of renewed keys must be included in the overall security assessment. A quantitative key budget, including authentication of key-renewal records, is a requirement for implementation. Pads are consumed and erased, and hash keys are replaced when required; both are replenished by key renewal.

### *5.2 Fail-safe policy and permission to operate*

Authentication cannot compel delivery: an adversary, including the AI system itself, can defeat a command-activated switch by blocking the command. The controller therefore also acts on the absence of authenticated traffic. The Control Center periodically sends an authenticated permission-to-operate message bound to a fresh random number issued by the controller, and the controller enters the predefined safe state if no valid permission arrives within a set time. Suppressing the channel then triggers the stop it was meant to prevent. The cost is that an outside party who cuts every path can force a stop. Redundant paths limit this, and they are inexpensive because authenticated messages may use any channel. Permission messages consume key (about 13 bit/s for one 128-bit tag every 10 s) and must be included in the key budget of Section 5.1.

Key-renewal links, whether KLJN or QKD, can likewise be jammed or cut. This halts replenishment but forges nothing: authentication continues on the existing reserve, and the safe state is entered only if the reserve falls below its threshold.

## 6. KLJN as the primary key-renewal mechanism

### *6.1 Principle*

In the following description, Alice and Bob denote the two communicating endpoints of a key-renewal link, for example, a trigger station and the Control Center. Alice and Bob each randomly connect a low ($R_L$) or high ($R_H$) resistor with its Johnson-like noise source to a shared wire [10-12]. In the LH (Alice-L, Bob-H) and HL (Alice-H, Bob-L) states the mean-square line voltage and current are identical, so Eve cannot tell which side holds which resistor, while each party knows its own choice and deduces the other's [10-12].

### *6.2 Suitability for a kill switch*

KLJN uses standard electronic components, needs no optical infrastructure, and is not sensitive to environmental conditions such as temperature fluctuations or vibration [9]. A kill-switch link needs very little key material: a command requires on the order of a hundred authentication bits, and keys are stockpiled continuously before any emergency, so the modest KLJN bit rate is not a limitation for the command itself.

### *6.3 Early experimental laboratory prototype*

A pair of KLJN communicators was designed, built and tested on a model line by Mingesz, et al. [15]. Results were obtained on a model line with a cable-capacitance-killer arrangement: a coaxial cable whose center wire carries the KLJN signal, while the shield is driven by a unity-gain (follower) amplifier fed by the voltage on the center wire. This arrangement eliminates the effect of cable capacitance, so the achievable key rate was limited only by the cable resistance.

| Range | Copper wire diameter | Secure key rate (single wire) |
| --- | --- | --- |
| 2 km | 0.7 mm | 100 bit/s |
| 20 km | 2.3 mm | 10 bit/s |
| 200 km | 7 mm | 1 bit/s |
| 2000 km | 21 mm | 0.1 bit/s |

The raw-bit error rate was 0.02% (99.98% fidelity). Current-injection breaking tests gave zero eavesdropped bits without triggering the alarm. Wire-resistance (Bergou–Scheuer–Yariv) attacks gave an upper limit of 0.19% eavesdropped raw bits, scaling with the inverse sixth power of the cable diameter. Hao's attack and resistor-inaccuracy attacks yielded zero information within measurement resolution. Note: To suppress transients, the prototype ramped the noise envelope around each switching event [15], which was shown to be insufficient [16]. A general transient attack defense protocol was developed and tested in [16], see Section 7.2.

### *6.4 Limitations and past disputes*

KLJN has not yet been commercialized and needs further R&D before production deployment [9]. Long links require thick or parallel wires; for a shutdown controller located within a few kilometers of the authority’s terminal, the 100 bit/s class rate is ample.

The security of KLJN had been disputed in some high-profile debates. For example, Bennett and Riedel argued in a preprint [22] that its security rests on an unphysical no-wave limit and that an eavesdropper who monitors the line perfectly can recover the key. The proponents’ reply [11] is that the eavesdropper, like Alice and Bob, can extract at most about $2\Delta f \cdot t$ independent samples of band-limited noise within a bit-exchange period of duration $t$, which bounds her information.

Gunn, Allison and Abbott [23] proposed and realized an experimental attack using an attenuator to emulate cable loss. According to the reply [24] that the attenuator’s internal T-type resistive divider, through its shunt resistor, broke the single Kirchhoff loop into two coupled loops, so the reported leak was an experimental artifact: the experiment did not test a KLJN system, and a fully defended system’s current-comparison check would have flagged it. See also [25,26] for the correct approach to wave-physics and circuitry issues [23].

## 7. Line integrity, transient and time defenses

Below, as an illustration of the potential technical security issues, a few examples and solutions are shown.

### *7.1 Line integrity and defense against active (invasive) attacks with a digital twin*

Alice and Bob measure their instantaneous terminal voltages and currents and exchange the records through the authenticated channel. The measured voltages drive a digital twin (cable simulator) of the line; the predicted currents are compared with the measured ones, which accounts for legitimate effects such as cable capacitance while revealing injected currents. A bit is discarded when the residual exceeds a pre-agreed threshold. This defense was demonstrated by LTSPICE simulation for ideal and practical KLJN systems [12]. The check is a protocol function performed during every bit exchange, not a maintenance task. This is an efficient defense against the man-in-the-middle-attack [20], too.

### *7.2 Transient attacks and their defense*

In a transient attack, Eve analyzes the cable transients during the first few fly times after the resistors are connected, before the reflected waves mix. Without a defense, her correct-guess probability reached about 0.9 [16]. The defense starts both noises at zero voltage, with the ratio of the initial slopes, $m_H$ and $m_L$, set to

$$\frac{m_H}{m_L} = \frac{R_H+Z_0}{R_L+Z_0} \tag{1}$$

where $Z_0$ is the characteristic impedance of the cable. With this defense, Eve's probability of successful bit guessing remained between 0.506 and 0.531 for observation windows of one to four fly times [16], and the residual leak is removed by privacy amplification. The same defense applies [17] to the Vadai-Mingesz-Gingl (VMG) KLJN variant (arbitrary resistors at proper, different noise temperatures) [18], applied separately to the HL and LH situations, giving 0.502–0.535. These results are LTSPICE simulations; hardware confirmation is a future task.

### *7.3 Time and system integrity under clock attacks*

Like QKD, KLJN is potentially vulnerable to clock attacks, in which Eve takes over the clock synchronization in the channel and introduces symmetric or asymmetric delays [19]. The data-comparison defenses of Section 7.1 require that Alice's and Bob's data and operations are synchronized, so time integrity and line integrity must be protected together. The required synchronization resolution is set by the flying time of the waves through the cable; for a 2 km range it is on the order of 10 microseconds, about a million times longer than the picosecond-range requirement of QKD [19].

The protocol of [19] combines time synchronization with the integrity check in four steps: (i) during each bit exchange period, Alice and Bob record their cable voltages and currents with their local time stamps (time tags); (ii) they exchange these records, authenticated by a hash encrypted with a small fraction of the previously generated secure key, so Eve cannot replace the data; (iii) each party feeds the measured voltages into the cable model (for a short cable, simply Ohm's law with the known wire resistance) and varies the relative time shift; the shift at which simulated and measured currents match gives Bob's clock offset, while a failure to match indicates an active attack on the line or a time asynchrony; (iv) because this does not directly yield the propagation time, simple authenticated synchronization messages are also exchanged at random times, which provide both the propagation time and the residual offset. After integrity-based synchronization the residual offset should be zero; a nonzero offset or a propagation time differing from the nominal value indicates an attack [19].

Following [19], the channel and the time synchronization are approved only if both checks pass. The protocol is resistant to arbitrary time-delay attacks and preserves both time and hardware integrity [19].

A refreshed key block is accepted only after the required authentication, line-integrity, and time-integrity checks pass, see also Section 5.2. Shutdown commands are verified using previously accepted authentication keys and persistent replay-protection state. Failure of a key-renewal session does not invalidate an existing emergency-key reserve; the response to loss of renewal capability is governed by the predefined fail-safe policy.

## 8. QKD as an alternative key-renewal layer

QKD can supply keys to the same authentication layer and is suitable where optical-fiber or free-space links exist, including satellite links [9]. Like KLJN, it needs an authenticated classical channel, privacy amplification and defenses against clock attacks. QKD requires specialized optical hardware, initial and continuous calibration, and active compensation of polarization, phase and timing drift caused by temperature and vibration [9]. It is therefore probably more expensive and more maintenance-intensive for a kill-switch application; a quantitative cost comparison remains to be done. A hybrid arrangement, KLJN within sites, QKD between distant sites, is also possible [9].

## 9. Brief comparison of KLJN and QKD

| Aspect | KLJN | QKD |
|---|---|---|
| Physical basis | Classical statistical physics, Kirchhoff's laws | Quantum physics |
| Medium | Wire (metallic conductor) | Optical fiber or free space |
| Environmental sensitivity | Not sensitive to temperature, vibration | Sensitive; active stabilization needed |
| Timing precision | ~μs | ~ps |
| Demonstrated range | 2–2000 km model line | Fiber and satellite links |
| Raw-bit leak before PA | Small [21]; IID statistics | Significant |
| Built-in integrity check | Authenticated V/I exchange + digital twin | Error-rate and parameter monitoring |
| Maturity | Prototype, not commercialized | Commercial products |
| Expected cost | Lower (standard electronics) | Higher (optical hardware) |

## 10. What is and is not secured

The list of a few important issues with KLJN:

| **Failure mode** | **Covered?** |
| --- | --- |
| Forged or modified command | Yes: information-theoretic authentication |
| Replayed command | Yes: authenticated sequence numbers |
| Passive eavesdropping on key renewal | Yes: with privacy amplification |
| Current-injection attack, man-in-the-middle attack, line modification | Yes: digital twin |
| Transient attack | Yes: Proper initialization (simulations) |
| Clock attack | Yes: integrated synchronization check |
| Blocked or cut link | Not by authentication; yes by fail-safe stop (Section 5.2) |
| Jammed or cut renewal link | Nothing is forged, the reserve keeps authenticating, and the safe state is entered only below the threshold. |
| Compromised endpoint | No – assumed protected |
| Wrong shutdown decision | No – outside scope |

## 11. Conclusions

An AI kill switch, whether or not legally mandated, requires a command path whose authenticity does not depend on the attacker's computational power, because the attacker may be a capable AI. Information-theoretic authentication with keys continuously renewed by KLJN provides such a path, with line integrity verified by an authenticated digital twin, time integrity by an integrated synchronization check, and known transient and current-injection attacks addressed by the cited countermeasures under their stated models and assumptions. A laboratory prototype has demonstrated operation with model lines representing distances from 2 to 2000 km. Because authentication cannot compel delivery, the controller also requires periodic authenticated permission to operate and fails toward a safe state when it lapses, so blocking the command path causes a stop and forging a permission is excluded by the authentication. QKD is a viable alternative layer, probably at higher cost and maintenance. Detection of dangerous AI and the triggering authority remain separate open problems.